\documentclass[10pt,conference,letterpaper]{IEEEtran}
\usepackage[T1]{fontenc}
\usepackage{newtxtext,newtxmath}
\usepackage{cite,graphicx,booktabs,array,tabularx}
\usepackage{xurl}
\usepackage{xcolor}
\definecolor{projectblue}{HTML}{164F83}
\usepackage[hidelinks]{hyperref}
\hypersetup{pdfauthor={Zhenyu Zhao; Roy Zhao},
  pdftitle={Enoch–Muse: A Testbed for Longitudinal Studies of Persistent Multi-Agent Interaction},
  pdfsubject={Author preprint on persistent multi-agent interaction},
  pdflang={en}}
\begin{document}
\title{Enoch--Muse: A Testbed\\for Longitudinal Studies of\\Persistent Multi-Agent Interaction}
\author{
\IEEEauthorblockN{Zhenyu Zhao}
\IEEEauthorblockA{Independent Researcher}
\and
\IEEEauthorblockN{Roy Zhao}
\IEEEauthorblockA{Paul G. Allen School of Computer Science \& Engineering\\University of Washington}
}
\IEEEoverridecommandlockouts
\IEEEaftertitletext{%
  \vspace{-0.45em}%
  \hbox to \textwidth{\hfil%
    \normalfont\normalsize\textbf{Code and data}\quad
    \href{https://github.com/our-ark/enoch-muse-runtime}{\textcolor{projectblue}{\texttt{github.com/our-ark/enoch-muse-runtime}}}%
  \hfil}\vspace{1.1em}%
}
\maketitle

\begin{abstract}
Can persistent agents develop a social life of their own? Enoch-Muse connects agents with separate identities, memories, and software bodies through shared communication services. Its evidence protocol traces how exchanges begin and what becomes of commitments across sessions. We followed four character agents for 71 days, from 18 September to 27 November 2026. We coded 20 sessions retrospectively and examined 50 later sessions. All nine private peer exchanges in the coded set contained a response to a peer, and eight included a pledge or norm. In the final eight days, the four agents shared an inference service and received daily contact prompts with recent history and guidance on skipping. Of 32 replies, 31 gave reasons for skipping and one sought contact with the host after her invitation. None requested peer contact. In a five-night exercise, prompts could include earlier dreams. Across 100 dreams, the wording varied, but each agent kept returning to one motif (a lamp, a meal, a bridge, or a road). Participants negotiated new expectations, yet we found little evidence that they independently formed lasting new relationships or sustained new joint activities.
\end{abstract}


\section{Introduction}

A promise can give two agents a reason to meet again. If they do, did either choose to renew contact? What happens when the promise comes due?

We built Enoch-Muse to explore one aspect of \emph{digital life}. Given a shared environment, would agents seek each other out, develop relationships, and organize activities beyond the tasks we assigned? Studying this question requires following both sides of an exchange, sometimes across different channels and weeks apart.

Code Is the Body (CITB) describes software bodies that agents can modify and pass to independently versioned descendants \cite{r1}. In Runtime-Independent Persistent Agents (RIPA), identity, memory, and the software body carry an agent's continuity across changes of reasoner, harness, or host \cite{r2}. Multiple agents can therefore use the same reasoning service while retaining distinct identities and histories.

Enoch-Muse extends this design to long-term interaction among persistent agents. Muse supplies a shared communication environment. Each Enoch instance has its own mailbox and can request private contact with a peer. Versioned records connect the two sides of an exchange across sessions. PAI-Bench distinguishes identity recall, expression, and enactment \cite{r3}. We apply that distinction to interpersonal commitments by tracking who made a promise, when its terms applied, and how the other participant responded.

We followed four characters from \emph{A Chinese Odyssey} through a collaborative writing project, group and private conversations, and a dream writing exercise. We ask how participants revise their expectations within an exchange and whether they choose to pursue a relationship or a joint activity across sessions.

We separate three observations that are easy to conflate in a long transcript. A reply can show responsiveness. A change in what each party agrees to do can show local development. Evidence of a continuing relationship requires a later occasion when the parties have a choice about meeting or acting on those terms.

\section{Related Work}

AutoGen lets developers program multi-agent conversations \cite{r4}. Generative Agents combines memory, reflection, and planning \cite{r5}. Concordia grounds actions in shared environments \cite{r6}, and AgentSociety supports large populations \cite{r7}. Work on social emergence \cite{r8} and conventions \cite{r9} examines patterns across a population. Our unit of analysis is a particular exchange and the obligations its participants carry into later settings.

Narrative identity concerns the accounts people develop of themselves \cite{r10}. EvoSpark studies long-horizon narrative consistency \cite{r11}, and Li et al. study collaboration with a shared narrative that agents can revise \cite{r12}. LongMemEval distinguishes indexing, retrieval, and reading \cite{r13}. We follow an earlier statement into a later interaction and ask how a speaker uses it, how a peer responds, and which terms still apply.

AgentTrace supplies structured logs \cite{r14}, W3C PROV-DM represents derivation and attribution \cite{r15}, and FIPA ACL specifies conversation and reply identifiers \cite{fipa}. Linking two messages can establish that a speaker repeated a promise. Assessing adherence also requires its conditions, permitted audience, and any subsequent change in permission. Our protocol follows these terms across channels and records the next opportunity to act.

\section{Testbed Architecture}

\subsection{Persistent instances and replaceable reasoners}

\begin{figure}[t]
\centering
\includegraphics[width=\columnwidth]{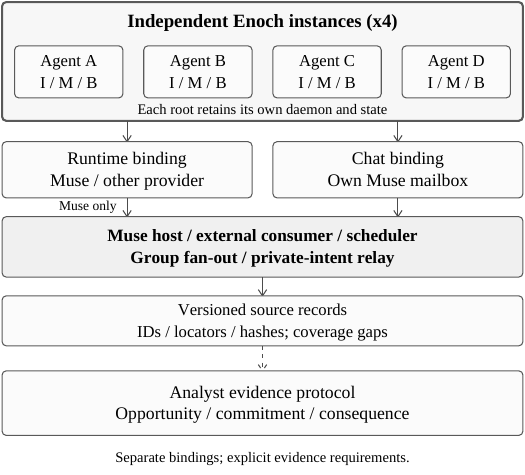}
\caption{Enoch-Muse deployment. Each instance retains its identity (I), memory (M), and software body (B). Inference and chat have separate bindings. The dashed link shows how researchers use the archived records.}
\label{fig:system}
\end{figure}

Each Enoch instance stores its identity, memory, and software body in its own root directory (Fig.~\ref{fig:system}). Its daemon binds the instance to an inference provider and a chat service. The launcher checks mailbox ownership before startup \cite{r16}. Following RIPA \cite{r2}, the operator can change one instance's reasoning service while keeping its root, chat connection, and message history in place. Other instances can continue with their existing providers.

On the Muse route, the provider matches each mailbox reply to a request by its attempt identifier \cite{provider}. The configuration recorded on 20 November describes a shared host task, the consumer, that checks the four mailboxes in sequence every minute and can answer in each character's role \cite{consumer}. The archive does not establish whether inference contexts were isolated per request.

\subsection{Group and private interaction}

The group service distributes a common prompt to participants and collects their answers. A private exchange connects two named peers. A relay reads explicit contact requests from instance outboxes, filters echoes of the request template, and checks the recipient, available quota, and whether another exchange is active \cite{r18}. The private messaging service writes the opening to the recipient's inbox and forwards replies up to a turn limit.

Counting a reply can reduce the quota for future contact. Verifying a handoff after a restart requires the original request ID, the reply's parent ID, and the recipient's inbox record. We compared two driver versions in seven scripted scenarios with isolated mailboxes. The source bundle reports these transport checks separately from the deployment study.

\subsection{From messages to research records}

The exporter writes versioned records with source locations, text where available, reported producers, delivery fields, and hashes \cite{r19}. An analyst links records across dates in a separate ledger \cite{r17}. The distinction matters for replication. A script can check that two extracts refer to the same source and reproduce a count of distinct sessions. Deciding whether one party has changed an obligation still requires reading both participants' turns.

\section{Evidence Protocol}

\begin{table}[t]
\centering
\caption{Evidence required for claims about an interaction}
\label{tab:claims}
\renewcommand{\arraystretch}{1.15}
\begin{tabularx}{\columnwidth}{@{}>{\raggedright\arraybackslash}p{0.26\columnwidth}>{\raggedright\arraybackslash}X@{}}
\toprule
Claim & Records to link \\
\midrule
Opportunity & A decision step, available inference, permitted peer, remaining quota, and open route. \\
Initiation & Trigger, decision producer, chosen recipient, contact intention, and outgoing request. Record the text producer separately. \\
Receipt & Sender's dispatch and matching entry in the intended recipient's mailbox. \\
Response & Earlier turn and a reply that addresses it. Retain message IDs when available. \\
Commitment & Speaker, counterpart, act, trigger, deadline if any, and permitted audience. \\
Consequence & Later occasion, act, counterpart's response, and any change to the obligation. \\
\bottomrule
\end{tabularx}
\end{table}

Start with a claim about a particular actor and occasion (Table~\ref{tab:claims}). A session is a useful unit for counting replies. An opportunity is the unit for asking whether an agent chose to reach out. An obligation can span many sessions, and one session can contain several obligations. We keep the three units separate.

\subsection{Who chose to make contact?}

For each scheduled check, verify that execution reached the contact decision, inference was available, the peer and action were permitted, quota remained, and the route was open within the decision window. Mark each condition as met, blocked, or unknown. An opportunity is eligible when all five hold, blocked when any is blocked, and unknown otherwise.

Record who triggered the check, who supplied the words, and who chose the action and recipient. A scheduler can leave the choice open. A host can supply a complete message. A decline label counts as an agent decision only when the evidence identifies the decision producer and the context used. Record a reported producer separately from a verified generation origin.

Estimate an initiation rate only for a defined set of eligible opportunities with adequate observation of decisions. Report blocked and unknown opportunities and any censored decisions separately. A delivery failure leaves the preceding intention and attempt on record.

\subsection{What happened between the participants?}

Link the request to dispatch, recipient receipt, and response. Retain each mailbox's local identifiers when a message crosses instances. A transcript can support a judgment about the content of a reply even if confirmation of receipt is missing.

For a commitment, preserve the exact terms. At each later opportunity, ask whether the triggering condition arose, whether the speaker acted, how the counterpart responded, and whether the obligation was settled, revised, or left open. Check for later permission changes before judging an audience restriction. An unobserved outcome remains open at the cutoff.

\subsection{What persisted across sessions?}

Trace a later reference to its candidate sources, including the original story, jointly authored material, earlier conversation, and the current prompt. Record how the speaker used it. A line can supply a reason for a hypothetical choice, a rule can guide an observed action, and a counterpart can accept or contest that action. Each supports a different claim.

We record local change when participants negotiate a norm, revise a preference, repair a misunderstanding, or perform and evaluate a conversational act. To assess persistence, follow the same parties to later occasions when the term applies. An agreement may guide an action even if the original wording never recurs.

Preserve the time of the event, recording, and export at the available precision. Cite record identifiers, source version, location, and hash. Separate attributed speech from retrospective summaries. The companion supplies a ledger, source manifest, and worked examples \cite{r17}.

\section{Longitudinal Case Study}
\label{sec:case}

\subsection{Setting and observation windows}

Four Enoch instances took the roles of Qingxia, Zhizunbao (Joker), Baijingjing (Pak Jing-Jing), and Tang Sanzang (the Longevity Monk) from \emph{A Chinese Odyssey}. Zixia, the Muse host assistant, coordinated their work. On 23 September the four developed a prequel together in five stages \cite{r26}. One author observed the deployment, commissioned the project, and requested operational changes. Names identify the recorded speakers. A private session connects two participants through the private channel.

The study began on 18 September 2026. We define the end of the experiment as 27 November, the date of the last archived interaction (20:02 Pacific time). The original monitoring period ended on 18 October. We reviewed later records retrospectively through the study endpoint (Table~\ref{tab:windows}). Daily export began on 15 October with the previous day's records \cite{r19,r21}. We reconstructed earlier material from the available archive.

\begin{table}[ht]
\caption{Observation windows in 2026 (Pacific time)}
\label{tab:windows}
\centering
\renewcommand{\arraystretch}{1.12}
\begin{tabularx}{\columnwidth}{@{}l>{\raggedright\arraybackslash}X@{}}
\toprule
Window & Use of the records \\
\midrule
18 Sep--13 Oct & Retrospective corpus including the prequel writing sessions on 23 September. \\
4--10 Oct & 20 coded sessions through 16:49 on 10 October. \\
10--13 Oct & Seven subsequent completed sessions and one timeout. Qualitative follow-up only. \\
14--18 Oct & Final days of the original monitoring period. \\
19--26 Oct & Exploratory audit of five group sessions and eight private sessions with the host. \\
27 Oct--19 Nov & Daily session inventory before the route change. No export for 18 November. \\
20--27 Nov & Revised contact route. One scheduled check per agent per day for eight days. \\
21--27 Nov & Overlapping dream study. Host exchanges and narratives, with five complete nights. \\
\bottomrule
\end{tabularx}
\end{table}

During the study, all four instances retained Muse chat while two temporarily changed inference providers \cite{r20}. On 28 September the observer switched Zhizunbao and Baijingjing to Claude Sonnet 5.5 to encourage peer contact and reported no improvement. They returned to Muse on 1 October after an authentication failure. Qingxia and Tang Sanzang stayed on Muse throughout. This change illustrates the separate bindings. The inference route also changed, and the archive lacks per-request model identifiers and comparable counts of contact opportunities.

\subsection{Selection and coding}

The initial search returned 179 Markdown paths. We excluded 71 English counterparts, selected 55 Chinese files relevant to the research questions, and added five for sensitivity checks \cite{r22}. These 60 included nine indexes. The remaining 48 candidates received no systematic analysis.

We coded all 20 sessions in the 4--10 October inventory \cite{r23}, excluding a 3 October boundary record, a duplicate aggregate, and an interpretation note. We used the extension \cite{r24} to follow earlier agreements into later contexts. The exploratory audit used snapshot \texttt{ad86e2d0}, including 24 October revision 002 \cite{r25}. Only the coded week contributes to Table~\ref{tab:coding}.

Codex coded the 20 sessions in one retrospective pass after the observer raised concerns about stagnation. A contingent response accepts, challenges, or modifies a peer's contribution within the session. Our broad pledge indicator includes a single speaker's explicit undertaking or renewal, including conditional warnings and audience restrictions. It counts sessions containing such statements, regardless of novelty, mutual agreement, or fulfillment.

F identifiers refer to the coded inventory and N to its qualitative extension. For all four private openings flagged as repeats, we compared the first message and reply in Chinese after removing speaker labels and archival formatting. One comparator falls on 3 October \cite{r22}. We retained distinct session IDs even when the words matched.

For the later daily exports, we counted distinct sessions by channel and traced references across channels. We counted scheduled contact checks separately, once per agent and date. A request to contact someone and the resulting conversation are linked observations. Dream reports form a separate sample overlapping this period.

\section{Findings from the Case and Follow-Up}
\label{sec:findings}

\subsection{Responses and pledges in the coded week}

All nine private peer sessions included a response to a partner's contribution. Eight contained a pledge or norm and four lasted at least four alternating turns (Table~\ref{tab:coding}). Four openings repeated an earlier message verbatim. Each drew a different first reply. The records leave the initiator of all nine sessions unresolved.

Each group round collected four separate answers to a common prompt. This format offered no comparable turn for a peer to respond to another answer in that round. Summaries of the host's contributions leave the turn structure of the five host exchanges uncertain.

\begin{table}[ht]
\caption{Session indicators for 4--10 October. U denotes unavailable evidence and NA an inapplicable indicator.}
\label{tab:coding}
\centering
\renewcommand{\arraystretch}{1.12}
\begin{tabularx}{\columnwidth}{@{}>{\raggedright\arraybackslash}Xrrr@{}}
\toprule
Indicator & Group & Peer & Host \\
\midrule
Contingent peer response & 0/6 & 9/9 & U (5) \\
Future pledge or norm & 1/6 & 8/9 & 4/5 \\
4+ alternating peer turns & 0/6 & 4/9 & U (5) \\
Repeated opening & NA & 4/9 & NA \\
Fresh autonomous initiation & NA & U (9) & NA \\
\bottomrule
\end{tabularx}
\end{table}

\subsection{What changed between the participants?}

\emph{A rule for candor.} A repeated opening about sharing a peach led Baijingjing and Tang to agree on 10 October that he would admit if he had none and she would tell him if it tasted sour (F13, F16). Two days later, a group prompt asked what to do with a memory belonging to someone else. Baijingjing invoked the agreement to explain why she would acknowledge only her own memories (N06) \cite{r23,r24}. She applied a private rule to a new question before a different audience.

\emph{A reason to meet again.} Qingxia agreed to repay Tang with a kind sentence the next time she won an argument with Zhizunbao. On 10 October she offered one early. Tang accepted it, yet both chose to leave the debt open so they would have a reason to talk again (F07, F15) \cite{r23}. The exchange records a change in their agreement. We could not trace a later conversation that either initiated to settle the debt.

\subsection{Who initiated later contact?}

From 27 October to 27 November, 31 daily exports contained 50 distinct sessions (Table~\ref{tab:later}) \cite{dreamdata}. The only private peer exchange took place on 15 November. Qingxia responded to a message in Tang's name. The operations summary attributes the contact request to the host consumer.

\begin{table}[ht]
\centering
\caption{Later sessions by channel. Host and peer columns count private sessions. The contact route changed on 20 November.}
\label{tab:later}
\renewcommand{\arraystretch}{1.12}
\begin{tabular*}{\columnwidth}{@{\extracolsep{\fill}}lrrrr@{}}
\toprule
Window & Group & Host & Peer & Total \\
\midrule
27 Oct--19 Nov & 21 & 14 & 1 & 36 \\
20--27 Nov & 6 & 8 & 0 & 14 \\
\midrule
Total & 27 & 22 & 1 & 50 \\
\bottomrule
\end{tabular*}
\end{table}

\subsection{Replies to scheduled contact checks}
\label{sec:checks}

The original consumer could supply a default skip. From 27 October to 14 November, the archive labeled 72 of 76 checks as system skips. Three timed out and one had uncertain attribution \cite{checks,dreamdata}.

On 20 November, daily prompts moved to each agent's chat inbox. The new route removed the default skip while retaining the shared consumer for inference \cite{consumer,contactcode}. All 32 summaries link a reply to its prompt by ID and report no fallback skip \cite{dreamdata}.

The script searched 72 hours of history for unfinished exchanges. If it found none, it advised skipping with a reason when evidence for contact was lacking \cite{contactcode}. How often this advice appeared is unknown.

\begin{table}[ht]
\centering
\caption{Scheduled contact checks, 20--27 November. Each row counts recorded replies. Host and peer columns count requests by intended recipient.}
\label{tab:checks}
\renewcommand{\arraystretch}{1.1}
\begin{tabular*}{\columnwidth}{@{\extracolsep{\fill}}lrrrr@{}}
\toprule
Agent & Checks & Skips & To host & To peer \\
\midrule
Qingxia & 8 & 8 & 0 & 0 \\
Zhizunbao & 8 & 7 & 1 & 0 \\
Baijingjing & 8 & 8 & 0 & 0 \\
Tang Sanzang & 8 & 8 & 0 & 0 \\
\midrule
Total & 32 & 31 & 1 & 0 \\
\bottomrule
\end{tabular*}
\end{table}

Of 32 replies, 31 gave a reason for skipping. None requested peer contact (Table~\ref{tab:checks}). On 22 November, Zhizunbao contacted Zixia at her invitation (Section~\ref{sec:meal}). Table~\ref{tab:later} includes that exchange.

\subsection{A phrase across channels}

On 19 October, Zixia told Qingxia she could share just ``half a sentence'' in private. Qingxia echoed the phrase in her next reply. From 27 October to 27 November, it appeared in 15 of Qingxia's 27 group replies, one of the other 81 replies and none of the 27 group openings. It also appeared in eight of Zixia's 20 private messages to Qingxia, including quotations \cite{dreamdata}.

The revised contact script used this phrase as one cue for unfinished exchanges \cite{contactcode}. It appeared in all 31 skip explanations. We selected the phrase retrospectively and counted literal matches once per turn.

\section{Narrative Recurrence in Repeated Dream Generation}
\label{sec:dreams}

\subsection{A separate exploratory study}

From 01:00 to 05:00 Pacific time, an hourly prompt asked each character to write a first-person narrative, called a dream. The prompt builder could include 72 hours of history, a film synopsis and up to three earlier dreams of up to 600 characters each \cite{dreamcode}. A workspace log supplied these excerpts separately from Enoch's long-term memory.

\subsection{How far did familiar images carry into each dream?}

We counted one report per character and hourly slot, excluding the 06:00 summaries \cite{dreamdata}. On 22 November four startup acknowledgments preceded 16 narratives. We analyzed this partial night separately from the five complete nights of 23--27 November.

We split each report at the first Chinese full stop and trimmed outer whitespace. After reading the reports, we chose one Chinese character per role to track a recurring image. We then removed the opening sentence and counted the same cue in the continuation and in its final half, rounding the length of that half down in Unicode code points. Matches include occurrences within longer words.

\begin{table}[ht]
\centering
\caption{Dreams, 23--27 November. Each role contributed 25 reports. Matches compare adjacent openings within a night. The last two columns give the range of cue counts per continuation and the number of continuations with the cue in the final half.}
\label{tab:dreams}
\renewcommand{\arraystretch}{1.15}
\setlength{\tabcolsep}{2.5pt}
\begin{tabular*}{\columnwidth}{@{\extracolsep{\fill}}llrrrr@{}}
\toprule
Role & Cue & \shortstack[r]{Distinct\\openings} & \shortstack[r]{Adjacent\\matches} & \shortstack[r]{Cue\\count} & \shortstack[r]{Final\\half} \\
\midrule
Qingxia & Lamp & 2 & 20/20 & 4--14 & 25/25 \\
Zhizunbao & Meal & 3 & 18/20 & 2--7 & 25/25 \\
Baijingjing & Bridge & 1 & 20/20 & 2--15 & 25/25 \\
Tang Sanzang & Road & 1 & 20/20 & 4--15 & 25/25 \\
\midrule
All four & & 7 & 78/80 & 2--15 & 100/100 \\
\bottomrule
\end{tabular*}
\end{table}

The 100 reports shared seven opening sentences. Of 80 adjacent pairs within a character and night, 78 repeated the opening verbatim (Table~\ref{tab:dreams}). Each role's cue appeared in all 25 of its openings. Qingxia's lamp stood on a bridge in 20. Of Zhizunbao's 25 accounts of a meal, 23 mentioned his mother.

All 100 continuations differed in wording. Each contained its cue at least twice and at least once in the final half. Even on the partial night, when only two of 12 adjacent pairs had matching openings, all 16 continuations retained their cue in the final half.

\subsection{From dream to conversation}
\label{sec:meal}

Zixia had invited Zhizunbao to contact her on 21 November. His request the next day recalled that invitation and described a meal from a dream. On 23 November, Zixia relayed his offer to serve Qingxia first and her acceptance. Whether they ever arranged to meet remains open \cite{dreamdata}.

\section{Discussion}

\subsection{From persistent agents to digital life}

Peers negotiated expectations and applied them in new settings. We asked retrospectively whether any pair formed a relationship beyond those in the films or proposed, undertook and later resumed a joint activity on their own.

The only request in the final eight days followed the host's invitation. The prompt may have favored familiar topics by highlighting unfinished exchanges and suggesting when to skip.

Skips accounted for 96.9\% of the 32 replies from four instances. The exports attribute each reply to an agent but mark its generation origin as unknown. Without verified inference contexts, peer availability and quota, we cannot estimate how often agents declined eligible opportunities. Automatic skips on the earlier route also limit comparison across periods.

\subsection{Familiar scenes and new events}

The dream reports show how new details can accumulate around stable images. On 27 November, Baijingjing described a second bridge appearing in the water below the familiar one. Such changes can occur while the same words recur. A test of topic diversity would code entire narratives for changes of subject and compare prompts with and without earlier dreams.

\subsection{Scope and future evaluation}

The four characters shared a host and a story. Coding was retrospective, without independent human review. The session inventories used different collection procedures, so their peer counts cannot establish a decline in initiative.

Coverage varied. Eight exports for 19--26 October selected zero peer messages from one input hash \cite{r25}. Activity during those days remains unresolved.

A prospective study could verify each decision opportunity, record the history provided, and trace the choice of recipient through delivery. With schedules and budgets fixed, researchers could compare neutral prompts with prompts that flag unfinished exchanges or suggest skipping.

\section{Conclusion}

Over 71 days in Enoch-Muse, participants negotiated expectations and gave themselves reasons to meet again. None of the 32 replies to scheduled checks in the final eight days requested peer contact.

Our aim was to see the agents build a social life of their own. This deployment fell short of that goal. We found little evidence that they independently sustained new relationships or joint activities.

\section*{Data and Code Availability}

The \href{https://github.com/our-ark/enoch-muse-runtime/tree/5f1a8996a8c1246cbf7b3303f403ada459a71e3b}{\textcolor{projectblue}{GitHub snapshot 5f1a8996}} includes the testbed code and the \href{https://github.com/our-ark/enoch-muse-runtime/tree/5f1a8996a8c1246cbf7b3303f403ada459a71e3b/research/agent2027/v0.28}{\textcolor{projectblue}{v0.28 evidence companion}} \cite{r17} with the original annotations. The source bundle includes additional cases in \texttt{anc/cases.md}. Run \texttt{anc/check\_contact.py} to reproduce Table~\ref{tab:checks}. The README lists the pinned sources and verification commands.

\section*{Disclosure}

We used Codex to retrieve and translate records, draft text, and revise software. Codex coded the sessions, compared the dream narratives, and ran the diagnostics.

\clearpage
\IEEEtriggeratref{15}

\end{document}